\documentclass[times, twoside]{StyleArXiv}
\usepackage{booktabs}
\usepackage{multicol,multirow}
\usepackage{orcidlink}
\usepackage{subcaption}
\usepackage{cleveref}
\usepackage{graphicx}%
\usepackage{multirow}%
\usepackage{amsmath,amssymb,amsfonts}%
\usepackage{comment}
\usepackage{braket}

\leadauthor{Siddhad et al.} 

\begin{document}

\title{QSTSENet: Lightweight Quantum Hybrid Architecture for EEG-based Cognitive Workload Detection}
\shorttitle{QSTSENet: Lightweight Quantum Hybrid Architecture for EEG-based Cognitive Workload Detection}

\author[1,\Letter]{Gourav~Siddhad~\orcidlink{0000-0001-5883-3863}}
\author[1]{Laura~Alejandra~Martinez-Tejada~\orcidlink{0000-0003-2373-6312}}
\author[1]{Natsue~Yoshimura~\orcidlink{0000-0002-7495-9113}}
\author[2]{Partha~Pratim~Roy~\orcidlink{0000-0002-5735-5254}}
\affil[1]{School of Computing, Institute of Science Tokyo, 226-8501 Yokohama, Japan}
\affil[2]{Department of Computer Science and Engineering, Indian Institute of Technology (ISM) Dhanbad, 826004, Jharkhand, India}
    
\maketitle



\begin{abstract}
Cognitive workload classification from electroencephalography (EEG) underpins brain-computer interfaces (BCIs) for operator monitoring, yet conventional deep CNN models carry parameter counts that impede edge and near-term quantum deployment. This study proposed QSTSENet that compresses EEG features through a spatial-first squeeze-and-excitation network before projecting them into a four-qubit variational quantum circuit (VQC) executed on a PennyLane state-vector simulator. On the IEEE STEW dataset, QSTSENet achieved competitive performance, with 74.9\% accuracy and 74.8\% macro-F1 on binary rest-vs-multitasking classification, while requiring only 1,687 parameters (6.6~KB) and 340.88K FLOPs, reducing computational cost by more than 95\% compared with EEGConformer (96.8\% fewer FLOPs and 97.9\% smaller model size). In contrast, the quantum-centric QSyncNet architecture remained at chance-level performance (50.0\%), consistent with training difficulties potentially associated with barren plateaus. Overall, QSTSENet achieved a favorable performance–efficiency trade-off, providing competitive EEG decoding performance with substantially lower computational cost and highlighting the potential of hybrid quantum–classical approaches for resource-efficient EEG decoding.
\end{abstract}
\begin{keywords}
Brain-Computer Interface (BCI) | Cognitive Workload | Electroencephalography (EEG) | Quantum Machine Learning (QML) | Variational Quantum Circuits (VQC) | NISQ
\end{keywords}


\begin{corrauthor}
drgsiddhad{\at}gmail.com
\end{corrauthor}


\section{Introduction}
\label{sec:intro}

Brain-computer interfaces (BCIs) have advanced considerably through the adoption of deep convolutional neural networks (CNNs) for decoding electroencephalography (EEG) signals. Cognitive workload classification, in particular, supports monitoring of operator fatigue and mental strain in mission-critical tasks~\cite{lim2018stew}. Architectures such as EEGNet~\cite{lawhern2018eegnet}, ShallowFBCSP~\cite{schirrmeister2017deep}, EEGConformer~\cite{song2022eeg}, and TSception~\cite{ding2020tsception} established strong baselines for spatial-temporal feature extraction, but their parameter counts continue to grow: EEGConformer requires more than 300~KB of parameters and 10 million FLOPs, which complicates edge deployment and precludes execution on the noisy intermediate-scale quantum (NISQ) devices of the current era~\cite{preskill2018quantum}.

Brain decoding from EEG has been dominated by two parallel lines of work. The first uses hand-crafted spectral and spatial features, including band-power extraction and common spatial patterns (CSP)~\cite{ang2008filter}, often combined with shallow classifiers; filter-bank CSPs extended this to multiple frequency bands and became the backbone of many classical BCI pipelines. The second line learns features end-to-end with CNNs~\cite{schirrmeister2017deep,lawhern2018eegnet}, and comprehensive reviews document the breadth of this shift from hand-crafted features to deep models~\cite{lotte2018review,roy2019deep,craik2019deep}. Within this landscape, compact architectures such as EEGNet introduced depthwise-separable convolutions to reduce parameter counts, TSception added multi-scale temporal kernels for emotion and workload decoding, and EEGConformer combined convolutional features with a self-attention transformer~\cite{vaswani2017attention} to improve accuracy at substantially higher cost~\cite{song2022eeg}. Attention-based and self-supervised EEG representations~\cite{kostas2021bendr} have since broadened the transformer lineage, while model-scaling and efficient-architecture ideas from computer vision~\cite{howard2017mobilenets,tan2019efficientnet} motivate compact EEG decoders. Channel-wise attention modules such as squeeze-and-excitation~\cite{hu2018squeeze} and convolutional block attention~\cite{woo2018cbam} have also begun to appear in EEG architectures, but their use within quantum-hybrid classifiers remains largely unexplored.

QML offers an alternative computational paradigm, mapping data into exponentially large Hilbert spaces~\cite{biamonte2017quantum, havlivcek2019supervised, schuld2019quantum}. A common remedy for high-dimensional EEG is a hybrid design in which a classical feature extractor compresses the input and a variational quantum circuit (VQC) performs the final transformation~\cite{havlivcek2019supervised, mitarai2018quantum, benedetti2019parameterized}. Prior work has explored quantum-neural-network filtering for BCI~\cite{gandhi2013quantum}, quantum machine learning applied to event-related-potential classification~\cite{cattan2023first}, quantum biosignal encoding in quEEGNet~\cite{koike2022queegnet}, and VQC-based EEG encoders in QEEGNet~\cite{chen2024qeegnet, chen2026exploring}, establishing a growing body of quantum-for-biosignal research that motivates the present study. More recently, quantum-inspired feature engineering has been proposed as a lightweight, interpretable alternative for EEG classification~\cite{alotaibi2026quantum}, and hybrid quantum-classical neural networks for EEG encoding have shown promising robustness to noise~\cite{chen2024qeegnet}. Quantum approaches to EEG are not, however, uniformly successful: when classical feature extraction is removed and raw EEG projections are embedded directly into qubit phases, models can suffer from severe optimization stagnation and trainability collapse, as predicted by barren-plateau analyses~\cite{mcclean2018barren, cerezo2021cost, wang2021noise}.

To address these dual challenges: the computational overhead of deep classical models and the trainability barriers of near-term quantum circuits, this paper presents QSTSENet, a lightweight hybrid quantum-classical architecture for cognitive workload classification. QSTSENet couples an ultra-compact classical front end (spatial-first convolutions and Micro squeeze-and-excitation attention) with a four-qubit variational quantum circuit (VQC) to decode workload states under edge and NISQ constraints. In addition, to investigate whether classical spatial-temporal feature extraction is strictly necessary, we design and benchmark a quantum-centric counterpart, QSyncNet. The primary contributions of this work are as follows:
\begin{enumerate}
    \item We design QSTSENet, a parameter-efficient quantum-classical hybrid classifier integrating spatial-first filtering, temporal MicroSE channel recalibration, and a 4-qubit VQC, achieving an ultra-compact footprint of 1,687 parameters (6.6~KB).
    \item To the best of the authors' knowledge, this work is the first to evaluate a quantum-classical hybrid classifier on an open cognitive-workload EEG benchmark (the IEEE STEW dataset). 
    \item QSTSENet achieves competitive decoding performance while reducing computational complexity by more than 95\% relative to EEGConformer.
    \item QSyncNet remains at chance-level performance when classical feature compression is minimized, highlighting the practical importance of the classical compression stage in the present architecture and suggesting training difficulties potentially associated with barren plateaus.
\end{enumerate}

The remainder of this paper is organized as follows. Section~\ref{sec:related} reviews classical EEG decoding, attention and efficiency modules, quantum machine learning, and prior quantum approaches to EEG and biosignals. Section~\ref{sec:method} describes the two proposed architectures (QSTSENet and QSyncNet, with an architecture diagram), and Section~\ref{sec:method}-Experiments covers the preprocessing pipeline, the STEW dataset, and the experimental setup. Section~\ref{sec:results} presents the binary, three-class, statistical, and complexity results for the five classical baselines, the proposed QSTSENet, and the quantum-centric QSyncNet. Section~V discusses the implications, including the limitations of the work, and Section~\ref{sec:conclusion} concludes with directions for future work.


\section{Related Work}
\label{sec:related}

This section situates the proposed architecture among four bodies of prior work: classical EEG decoding, attention and efficiency modules, quantum machine learning, and quantum models applied to EEG and biosignals.

EEG decoding has historically relied on hand-crafted spectral and spatial features. Band-power extraction and common spatial patterns (CSP) remain the backbone of many classical BCI pipelines~\cite{ang2008filter}, and filter-bank extensions across multiple frequency bands proved effective for motor-imagery and workload decoding before the deep-learning era. Several surveys document the subsequent shift from hand-crafted features to end-to-end networks~\cite{lotte2018review,roy2019deep,craik2019deep}. ShallowFBCSP~\cite{schirrmeister2017deep} combined temporal convolutions with spatial filters to approximate band-power extraction, building on the filter-bank CSP lineage~\cite{ang2008filter}, and DeepConvNet~\cite{schirrmeister2017deep} demonstrated that deeper architectures could learn comparable features end-to-end. EEGNet~\cite{lawhern2018eegnet} introduced depthwise separable convolutions and became a compact reference model for BCI. TSception~\cite{ding2020tsception} applied multi-scale temporal kernels for emotion and workload decoding with a small parameter footprint. More recently, EEGConformer~\cite{song2022eeg} combined convolutional features with a self-attention transformer~\cite{vaswani2017attention}, improving accuracy at the cost of a substantially larger model. Transformer-based EEG representation learning has since become an active research direction~\cite{kostas2021bendr}, extending the self-attention lineage that EEGConformer exemplifies.

Squeeze-and-Excitation (SE) blocks~\cite{hu2018squeeze} recalibrate channel-wise feature responses through global average pooling followed by two fully connected layers, and have been adopted widely in computer vision and, more recently, in EEG architectures. Complementary channel and spatial attention has been proposed through convolutional block attention modules~\cite{woo2018cbam}. The efficiency objectives that motivate compact EEG decoders are shared with parameter-efficient CNN design more broadly, from depthwise separable convolutions~\cite{howard2017mobilenets} to compound model scaling~\cite{tan2019efficientnet}, which explicitly trade accuracy against computational cost. These efficiency principles inform the MicroSE design of QSTSENet and motivate the accuracy-per-FLOP framing used in the Pareto analysis.

QML~\cite{biamonte2017quantum} has been proposed for biomedical signal processing, with quantum feature maps~\cite{havlivcek2019supervised} and hybrid classical-quantum classifiers as the dominant design pattern for NISQ-simulated execution. Parameterized quantum circuits provide an expressibility and trainability framework for such models~\cite{benedetti2019parameterized}, and quantum circuit learning formulates the parameterized circuit as a differentiable layer inside a classical pipeline~\cite{mitarai2018quantum}. Feature-space methods interpret quantum embeddings as kernels in an exponentially large Hilbert space~\cite{schuld2019quantum}, while early proposals for near-term quantum classifiers~\cite{farhi2018classification} and quantum convolutional layers inserted inside classical networks~\cite{henderson2020quanvolutional} established the two patterns that a hybrid EEG decoder combines. Variational quantum algorithms supply the broader framework~\cite{cerezo2021variational}. A central obstacle for QML is the barren-plateau phenomenon, in which the variance of cost-function gradients vanishes exponentially with circuit size, making training intractable~\cite{mcclean2018barren}; the severity of this effect depends on the cost function and circuit structure~\cite{cerezo2021cost}, and it is further exacerbated by device noise~\cite{wang2021noise}. The NISQ era thus imposes both qubit and circuit-depth constraints~\cite{preskill2018quantum}, motivating hardware-efficient ansatzes~\cite{kandala2017hardware} and error-mitigation strategies~\cite{temme2017error} for any circuit that aspires to physical execution.

Quantum approaches to EEG are not new: quantum-neural-network filtering for BCI was reported over a decade ago~\cite{gandhi2013quantum}. More recent work has applied quantum machine learning to the classification of event-related potentials~\cite{cattan2023first} and to biosignal encoding in the quEEGNet architecture~\cite{koike2022queegnet}. QEEGNet~\cite{chen2024qeegnet} introduced VQC-based EEG encoders and has been extended to cross-task and cross-dataset encoding~\cite{chen2026exploring}. Two recent contributions are particularly relevant: a hybrid quantum-classical neural network for EEG encoding that reported consistent outperformance of classical EEGNet on most participants with improved robustness to noise~\cite{chen2024qeegnet}, and a quantum-inspired feature-engineering framework for explainable EEG classification that emphasizes computational efficiency and interpretability~\cite{alotaibi2026quantum}. These efforts establish a growing body of quantum-for-biosignal prior work; our study extends it by operating on the cognitive-workload task with a spatial-first efficiency front end and by benchmarking the resulting hybrid against classical baselines under identical protocol~\cite{jayaram2018moabb}.

A closely related hybrid quantum-classical framework for EEG-based flow-state estimation used a 4-qubit variational quantum classifier on a single-subject Muse headband dataset~\cite{vernik2026hybrid}; its target is real-time cognitive-engagement estimation rather than workload classification, and it was evaluated on a proprietary single-subject recording rather than on an open workload benchmark. To the best of the authors' knowledge, QSTSENet is the first quantum-classical hybrid classifier evaluated on the IEEE STEW dataset and the first to apply a variational quantum circuit to a cognitive-workload EEG classification task on an open workload benchmark.


\section{Methodology}
\label{sec:method}

\begin{figure}[!t]
    \centering
  \begin{subfigure}[t]{0.48\columnwidth}
    \centering
    \includegraphics[width=\linewidth]{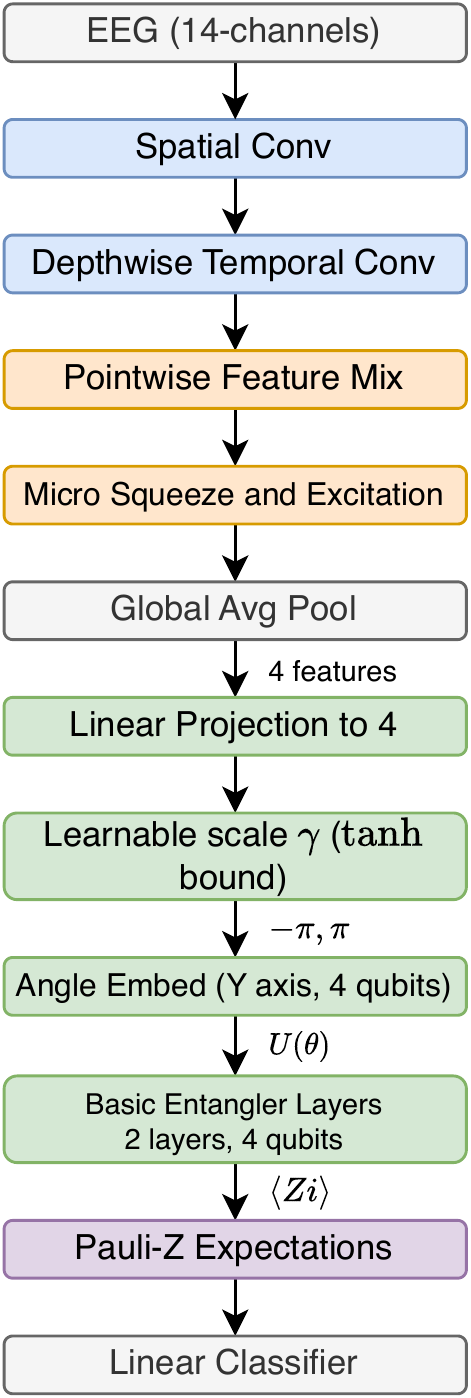}
    \caption{QSTSENet}
    \label{fig:architecture}
  \end{subfigure}
  \hfill
  \begin{subfigure}[t]{0.48\columnwidth}
    \centering
    \includegraphics[width=\linewidth]{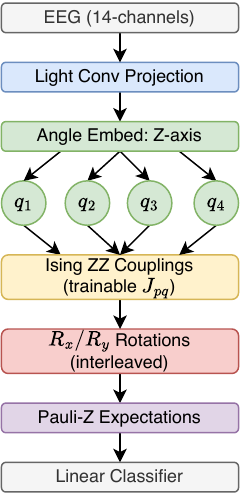}
    \caption{QSyncNet}
    \label{fig:qsyncnet_architecture}
  \end{subfigure}
\caption{(a) QSTSENet architecture: classical STSE-Net front end feeds a four-feature projection that is angle-embedded into four qubits; the quantum circuit applies two BasicEntanglerLayers, and Pauli-$Z$ expectation values are passed to a linear classifier. (b) QSyncNet quantum-centric architecture: a lightweight convolutional projection prepares the 14-channel input, which is angle-embedded on the $Z$ axis into four qubits. Trainable Ising $ZZ$-couplings model inter-channel phase synchronization directly through entanglement, interleaved with single-qubit $R_X$/$R_Y$ rotations; Pauli-$Z$ expectation values are passed to a linear classifier.}
\label{fig:architectures}
\end{figure}

This section describes the evaluated architectures (Fig.~\ref{fig:architectures}) and the experimental design used to evaluate them.

\subsection{QSTSENet Architecture}
\label{sec:qstsenet}
QSTSENet (Quantum Spatial-Temporal Squeeze-and-Excitation Network) couples a spatial-first STSE-Net feature extractor with a four-qubit VQC classifier. The classical front end applies a spatial convolution over all input EEG channels (a CSP-like virtual-channel projection), followed by a depthwise temporal convolution, a pointwise feature-mixing convolution, and a Micro squeeze-and-excitation (MicroSE) block~\cite{hu2018squeeze} with a reduction ratio of $r = 4$. Specifically, the MicroSE block computes a channel-wise summary statistic via temporal global average pooling:
\begin{equation}
    e_m = \frac{1}{T} \sum_{t=1}^{T} x_m(t),
\end{equation}
where $x_m(t)$ represents the intermediate feature activation for feature channel $m \in \{1, \ldots, M\}$ at discrete time sample $t \in \{1, \ldots, T\}$, $T$ is the temporal sequence length ($T = 128$), and $e_m \in \mathbb{R}$ denotes the resulting squeeze descriptor for channel $m$. The squeezed descriptor vector $\mathbf{e} = [e_1, \ldots, e_M]^\top$ is then passed through two fully connected layers to generate channel recalibration weights, which scale the feature maps via channel-wise multiplication.

Following recalibration, the feature maps are pooled globally across time and projected via a linear layer to a compact vector $\mathbf{v} \in \mathbb{R}^n$ with $n = 4$ features. To prepare these continuous classical features for quantum phase rotation, each component $v_q$ ($q \in \{1, \ldots, n\}$) is scaled by a learnable parameter $\gamma \in \mathbb{R}$ and bounded via a hyperbolic tangent activation $\tanh(\cdot)$ such that the resulting rotation angle lies within $[-\pi, \pi]$. These four features are subsequently mapped into an $n$-qubit register using angle embedding along the Pauli-$Y$ axis:
\begin{equation}
    \ket{\psi(\mathbf{v})} = \bigotimes_{q=1}^{n} R_Y\big(\gamma \cdot \tanh(v_q)\big) \ket{0},
\end{equation}
where $\ket{0}$ represents the ground state of each individual qubit, $\bigotimes_{q=1}^{n}$ denotes the Kronecker tensor product over the $n = 4$ qubits indexed by $q \in \{1, \ldots, n\}$, and $R_Y(\phi) = \exp(-\mathrm{i}\phi Y / 2)$ is the single-qubit rotation operator about the Pauli-$Y$ axis, parameterized by angle $\phi = \gamma \cdot \tanh(v_q)$ with Pauli matrix $Y = \begin{pmatrix} 0 & -\mathrm{i} \\ \mathrm{i} & 0 \end{pmatrix}$ and imaginary unit $\mathrm{i} = \sqrt{-1}$.

The embedded state $\ket{\psi(\mathbf{v})}$ is then processed by a variational quantum circuit composed of two layers ($L = 2$) of \texttt{BasicEntanglerLayers}, denoted by the parameterized unitary operator $U(\theta)$:
\begin{equation}
    \ket{\psi_{\mathrm{out}}} = U(\theta) \ket{\psi(\mathbf{v})}, \qquad
    \mathbf{a} = W \left[ \langle Z_1 \rangle, \ldots, \langle Z_n \rangle \right]^{\top} + b ,
\end{equation}
where $\theta \in \mathbb{R}^{L \times n}$ represents the trainable circuit rotation angles ($L = 2$ layers across $n = 4$ qubits, yielding exactly 8 variational parameters), $\ket{\psi_{\mathrm{out}}}$ denotes the output quantum state, and $\langle Z_q \rangle = \bra{\psi_{\mathrm{out}}} Z_q \ket{\psi_{\mathrm{out}}} \in [-1, 1]$ represents the quantum expectation value of the Pauli-$Z$ observable measured on the $q$-th qubit. The assembled expectation vector $[\langle Z_1 \rangle, \ldots, \langle Z_n \rangle]^\top \in \mathbb{R}^n$ is projected to classification logits $\mathbf{a} \in \mathbb{R}^K$ by a classical linear layer defined by trainable weight matrix $W \in \mathbb{R}^{K \times n}$ and bias vector $b \in \mathbb{R}^K$, where $K$ is the number of target classes. The complete model contains 1,687 trainable parameters (6.6~KB in 32-bit storage), of which 8 reside in the variational circuit.

Figure~\ref{fig:architecture} shows the full QSTSENet architecture. The classical front end (spatial convolution, depthwise temporal convolution, pointwise feature-mixing convolution, MicroSE block, and global average pooling) feeds a four-feature projection that is angle-embedded into four qubits; the quantum circuit applies two BasicEntanglerLayers, and Pauli-$Z$ expectation values are passed to a linear classifier.

\subsection{QSyncNet Architecture}
\label{sec:qsyncnet}
QSyncNet was designed as a quantum-centric counterpart that minimizes classical feature extraction (Fig.~\ref{fig:qsyncnet_architecture}). It uses four qubits ($n_{\text{qubit}}=4$, with the $0.8$~KB model size matching this configuration at 14 channels). The 14-channel EEG chunk is first projected to a small number of phase features by two lightweight convolutional stages (these stages are parameter-light preparation, and are not a classical feature extractor in the sense of QSTSENet's STSE-Net front end), and the resulting values are embedded into qubit phases via angle embedding on the $Z$ axis. Trainable Ising ZZ-couplings then model inter-channel phase synchronization directly through entanglement:
\begin{equation}
    U_{ZZ}(J_{pq}) = \exp\left(-\mathrm{i} \frac{J_{pq}}{2} Z_p \otimes Z_q\right),
\end{equation}
where $J_{pq} \in \mathbb{R}$ is the trainable coupling parameter representing the interaction angle between qubits $p$ and $q$, $Z_p$ and $Z_q$ denote the Pauli-$Z$ operators acting on the $p$-th and $q$-th qubits, respectively, $\otimes$ denotes the tensor product, and $\mathrm{i} = \sqrt{-1}$ is the imaginary unit. These entangling operations are interleaved with single-qubit parameterized rotations $R_X$ and $R_Y$, and the resulting Pauli-$Z$ expectation values are mapped to class predictions through a linear classifier. QSyncNet therefore tests whether functional connectivity can be learned natively in the quantum circuit without a classical spatial-temporal feature extractor; its design parallels prior proposals for qubit EEG encoders~\cite{chen2024qeegnet} while sharing no classical feature backbone with them.

\subsection{Dataset and Preprocessing}
The simultaneous task EEG workload (STEW) dataset~\cite{lim2018stew} consists of raw EEG data of 48 participants who participated in a multitasking workload experiment that utilized the simultaneous capacity (SIMKAP) multitasking test. The signals were captured using the Emotiv EPOC EEG headset, with 16-bit A/D resolution, 128 Hz sampling frequency, and 14 channels according to the 10–20 international system with two reference channels. There are two parts to the experiment. First, the data was acquired for 2.5 min with participants at rest or ``No task''. Next, participants performed the SIMKAP test with EEG being recorded and the final 2.5 min were used as the workload condition. Participants rated their perceived mental workload after each segment of the experiment on a rating scale of 1–9. For the experiment, two classification conditions were formulated: (1) 2-Class: rest versus multitasking (SIMKAP) and (2) 3-Class: low workload (rating $\le 3$), medium workload (4--6), and high workload ($\ge 7$).

The dataset is used with a sampling rate of 128~Hz, identical to the acquisition frequency. Continuous EEG signals were segmented into 1-second windows of 128 samples with a 50\% sliding-window overlap (i.e., each window advances by 64 samples). Each signal chunk $X \in \mathbb{R}^{C \times T}$, with $C = 14$ electrode channels and temporal length $T = 128$ samples, was normalized per channel to zero mean and unit variance:
\begin{equation}
    X_{\mathrm{norm}}(c, t) = \frac{X(c, t) - \mu_c}{\sigma_c + \epsilon},
\end{equation}
where $X(c, t)$ is the raw voltage amplitude for electrode channel $c \in \{1, \ldots, C\}$ at discrete sample time $t \in \{1, \ldots, T\}$, $X_{\mathrm{norm}}(c, t)$ is the corresponding standardized amplitude, and $\mu_c = \frac{1}{T}\sum_{t=1}^{T} X(c, t)$ and $\sigma_c = \sqrt{\frac{1}{T}\sum_{t=1}^{T} (X(c, t) - \mu_c)^2}$ denote the temporal sample mean and standard deviation of channel $c$, respectively. Here, $\epsilon = 10^{-8}$ is a small positive constant added to prevent division by zero in flat or low-variance segments. Per-channel z-scoring bounds the amplitude range seen by subsequent quantum embedding layers and mitigates inter-subject baseline shifts. The 1-second window length follows established temporal scales in deep-learning-based workload decoding~\cite{kingphai2021eeg}.

\subsection{Experimental Setup}
\label{sec:experimental}
All models were implemented in PyTorch 2.0 with PennyLane 0.31~\cite{bergholm2018pennylane}, and every quantum circuit was executed on the \texttt{default.qubit} state-vector simulator; no quantum hardware was used. Models were trained with the Adam optimizer (learning rate $10^{-3}$, weight decay $10^{-4}$) for at most 50 epochs with batch size 32, using a ReduceLROnPlateau scheduler (patience 10, factor 0.5). Class imbalance was addressed with class-weighted cross-entropy:
\begin{equation}
    \mathcal{L} = - \sum_{k=1}^{K} w_k\, y_k \log(\hat{y}_k),
\end{equation}
where $\mathcal{L}$ represents the total scalar training loss, $K$ is the number of target classes ($K = 2$ for binary rest vs. multitasking classification, and $K = 3$ for three-level workload classification), and $k \in \{1, \ldots, K\}$ indexes each class. The variable $y_k \in \{0, 1\}$ is the one-hot ground-truth indicator ($y_k = 1$ if the sample belongs to class $k$, and $0$ otherwise), $\hat{y}_k \in (0, 1)$ is the model's predicted class probability obtained via softmax normalization over the classifier logits $\mathbf{a}$ ($\hat{y}_k = \exp(a_k) / \sum_{j=1}^K \exp(a_j)$), and $w_k \in \mathbb{R}^+$ denotes the inverse-frequency weight assigned to class $k$ to penalize minority-class misclassifications proportionally. All results were obtained with stratified 5-fold cross-validation in a subject-independent split, and each model was trained with a single hyperparameter configuration. Accuracy, macro-F1, model size, and FLOPs were reported for all models; FLOPs were estimated with the \texttt{thop} profiler.

For statistical analysis, predictions for each participant were obtained exclusively from the fold in which that participant was held out from training, and one out-of-fold accuracy was calculated for each participant and model. Accuracy was used as the primary metric for inferential statistical analysis, whereas macro-F1 was reported descriptively.


\section{Results}
\label{sec:results}

\begin{table*}[!t]
\centering
\caption{Performance comparison of all the methods on STEW dataset with 5-Fold CV}
\label{tab:results}
\begin{tabular}{lcccccc}
\toprule
 & \multicolumn{2}{c}{\textbf{2 Class}} & \multicolumn{2}{c}{\textbf{3 Class}} \\
\textbf{Model} & \textbf{Accuracy (\%)} & \textbf{Macro-F1 (\%)} & \textbf{Accuracy (\%)} & \textbf{Macro-F1 (\%)} & \textbf{Size (KB)} & \textbf{FLOPs} \\
\midrule
EEGNet~\cite{lawhern2018eegnet} & 75.6 $\pm$ 3.8 & 75.4 $\pm$ 4.1 & 46.3 $\pm$ 2.1 & 43.0 $\pm$ 2.7 & 5.7 & 2.08M \\
ShallowFBCSP~\cite{schirrmeister2017deep} & 75.4 $\pm$ 3.3 & 75.4 $\pm$ 3.3 & 46.5 $\pm$ 3.0 & 45.2 $\pm$ 2.7 & 92.4 & 7.60M \\
EEGConformer~\cite{song2022eeg} & 75.4 $\pm$ 2.5 & 75.2 $\pm$ 2.5 & 46.1 $\pm$ 3.6 & 43.5 $\pm$ 1.9 & 311.5 & 10.69M \\
DeepConvNet~\cite{schirrmeister2017deep} & 72.9 $\pm$ 4.3 & 71.8 $\pm$ 4.9 & 46.0 $\pm$ 4.2 & 41.8 $\pm$ 5.5 & 555.5 & 6.23M \\
TSception~\cite{ding2020tsception} & 72.2 $\pm$ 2.6 & 72.1 $\pm$ 2.8 & 44.7 $\pm$ 2.3 & 42.9 $\pm$ 1.9 & 4.4 & 106.52K \\
\midrule
\textbf{QSTSENet (Proposed)} & \textbf{74.9 $\pm$ 3.3} & \textbf{74.8 $\pm$ 3.3} & \textbf{45.0 $\pm$ 3.4} & \textbf{44.2 $\pm$ 4.0} & \textbf{6.6} & \textbf{340.88K} \\
QSyncNet & 50.0 $\pm$ 0.0 & 33.3 $\pm$ 0.0 & 33.3 $\pm$ 0.0 & 17.9 $\pm$ 4.6 & 0.8 & 58.56K \\
\bottomrule
\end{tabular}
\end{table*}

\subsection{Binary Classification}
Table~\ref{tab:results} reports accuracy and macro-F1 for all models on the 2-class rest-versus-multitasking task. The five classical baselines (EEGNet, ShallowFBCSP, EEGConformer, DeepConvNet, TSception) are established architectures from the literature; QSTSENet is the proposed hybrid architecture; and QSyncNet is a quantum-centric architecture evaluated in this study. EEGNet achieved the highest accuracy (75.6\% $\pm$ 3.8), followed by ShallowFBCSP (75.4\% $\pm$ 3.3) and EEGConformer (75.4\% $\pm$ 2.5). QSTSENet reached 74.9\% $\pm$ 3.3 accuracy and 74.8\% $\pm$ 3.3 macro-F1, within 0.7 points of the best model while requiring 6.6~KB of parameters. QSyncNet collapsed to 50.0\% accuracy, i.e., chance level.

\subsection{Three-Class Classification}
Table~\ref{tab:results} reports the 3-class low/medium/high workload results. Among the models that learn discriminative features, accuracy clustered between 44.7\% and 46.5\%; QSTSENet reached 45.0\% $\pm$ 3.4. The narrow spread indicates that the 3-class task is substantially more difficult for every architecture and that the current feature representation reaches a ceiling near 45--47\%. QSyncNet remained at chance-level performance (33.3\%), indicating that the present quantum-centric configuration failed to discriminate the three workload levels on this dataset.

\subsection{Statistical Comparison of Model Performance}

\begin{figure}[!t]
\centering
\includegraphics[width=\linewidth]{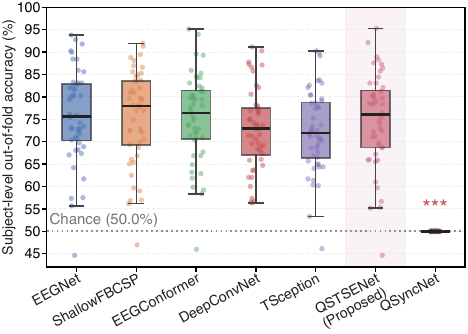}
\caption{Subject-level out-of-fold accuracy distributions across all participants for binary classification. No pairwise comparison between QSTSENet and the classical baselines reached statistical significance after Holm correction. QSyncNet performed significantly worse than each of the other architectures.}
\label{fig:accuracy_boxplots}
\end{figure}

\begin{table}[!t]
\centering
\caption{Subject-level post-hoc pairwise comparisons using out-of-fold accuracies (Wilcoxon signed-rank tests with Holm correction).}
\label{tab:stats_subject}
\resizebox{\columnwidth}{!}{%
\begin{tabular}{lcccc}
\toprule
\textbf{Model} & \textbf{Mean Diff.} & \textbf{$W$} & \textbf{$p_{\mathrm{raw}}$} & \textbf{$p_{\mathrm{adj}}$ (Holm)} \\
\midrule
\multicolumn{5}{l}{\textbf{2-Class: Proposed QSTSENet vs. Classical Baselines}} \\
\midrule
EEGNet~\cite{lawhern2018eegnet} & $-0.83\%$ & 454.0 & 0.244 & 0.733 \\
ShallowFBCSP~\cite{schirrmeister2017deep} & $-0.59\%$ & 487.5 & 0.303 & 0.733 \\
EEGConformer~\cite{song2022eeg} & $-0.46\%$ & 561.0 & 0.782 & 0.782 \\
DeepConvNet~\cite{schirrmeister2017deep} & $+2.10\%$ & 445.5 & 0.144 & 0.575 \\
TSception~\cite{ding2020tsception} & $+2.57\%$ & 350.0 & 0.024 & 0.118 \\
\midrule
\multicolumn{5}{l}{\textbf{2-Class: QSyncNet vs. Other Architectures}} \\
\midrule
EEGNet~\cite{lawhern2018eegnet} & $-25.73\%$ & 1.0 & $< 10^{-8}$ & $< 10^{-7}$ \\
ShallowFBCSP~\cite{schirrmeister2017deep} & $-25.49\%$ & 1.0 & $< 10^{-8}$ & $< 10^{-7}$ \\
EEGConformer~\cite{song2022eeg} & $-25.35\%$ & 1.0 & $< 10^{-8}$ & $< 10^{-7}$ \\
DeepConvNet~\cite{schirrmeister2017deep} & $-22.79\%$ & 0.0 & $< 10^{-8}$ & $< 10^{-7}$ \\
TSception~\cite{ding2020tsception} & $-22.32\%$ & 2.0 & $< 10^{-8}$ & $< 10^{-7}$ \\
QSTSENet (Proposed) & $-24.90\%$ & 2.5 & $< 10^{-8}$ & $< 10^{-7}$ \\
\midrule
\multicolumn{5}{l}{\textbf{3-Class: Proposed QSTSENet vs. Classical Baselines}} \\
\midrule
EEGNet~\cite{lawhern2018eegnet} & $-1.75\%$ & 443.5 & 0.404 & 1.000 \\
ShallowFBCSP~\cite{schirrmeister2017deep} & $+1.10\%$ & 451.5 & 0.612 & 1.000 \\
EEGConformer~\cite{song2022eeg} & $+2.04\%$ & 467.0 & 0.569 & 1.000 \\
DeepConvNet~\cite{schirrmeister2017deep} & $-3.33\%$ & 358.5 & 0.073 & 0.363 \\
TSception~\cite{ding2020tsception} & $+0.41\%$ & 514.0 & 0.968 & 1.000 \\
\midrule
\multicolumn{5}{l}{\textbf{3-Class: QSyncNet vs. Other Architectures}} \\
\midrule
EEGNet~\cite{lawhern2018eegnet} & $-15.38\%$ & 126.5 & $< 0.001$ & $< 0.001$ \\
ShallowFBCSP~\cite{schirrmeister2017deep} & $-12.53\%$ & 216.5 & 0.001 & 0.003 \\
EEGConformer~\cite{song2022eeg} & $-11.58\%$ & 240.5 & 0.002 & 0.004 \\
DeepConvNet~\cite{schirrmeister2017deep} & $-16.95\%$ & 117.5 & $< 0.001$ & $< 0.001$ \\
TSception~\cite{ding2020tsception} & $-13.22\%$ & 202.0 & $< 0.001$ & 0.001 \\
QSTSENet (Proposed) & $-13.63\%$ & 261.0 & 0.004 & 0.004 \\
\bottomrule
\end{tabular}}
\end{table}

To avoid treating cross-validation folds as independent sampling units, statistical analyses were conducted using subject-level out-of-fold accuracies. For each participant, accuracy was calculated from predictions obtained only when that participant was included in the held-out test fold. Because the accuracy distributions were not considered suitable for parametric repeated-measures analysis, differences across the seven architectures were assessed using the non-parametric Friedman test separately for the binary and three-class tasks.

When the omnibus test was significant, post-hoc pairwise comparisons were performed using Wilcoxon signed-rank tests. Two sets of comparisons were examined: (1)~QSTSENet versus each of the five classical baselines and (2)~QSyncNet versus each of the other six architectures. Family-wise error rates were controlled using the Holm correction within each set of comparisons.

For binary classification, the Friedman test revealed a significant overall difference in accuracy across the seven architectures ($\chi^2(6) = 109.84$, $p < 10^{-20}$). Post-hoc pairwise comparisons showed that QSyncNet performed significantly worse than the other architectures (all Holm-adjusted $p < 10^{-7}$; Table~\ref{tab:stats_subject}). In contrast, no significant pairwise differences were detected between QSTSENet and any of the classical baselines after Holm correction (all adjusted $p > 0.05$). The observed mean accuracy differences between QSTSENet and the classical baselines ranged from $-0.83$ to $+2.57$ percentage points.

For the three-class task, the Friedman test likewise revealed a significant overall difference across architectures ($\chi^2(6) = 34.76$, $p = 4.81 \times 10^{-6}$). QSyncNet again performed significantly worse than the other architectures (all Holm-adjusted $p \le 0.004$; Table~\ref{tab:stats_subject}), whereas no significant pairwise differences were detected between QSTSENet and the classical baselines after Holm correction (all adjusted $p > 0.05$).

Taken together, these results indicate that QSTSENet achieved decoding accuracy within the range of the classical baselines while requiring substantially lower computational resources.

\subsection{Computational Complexity}
\begin{figure}[!t]
\centering
\includegraphics[width=\columnwidth]{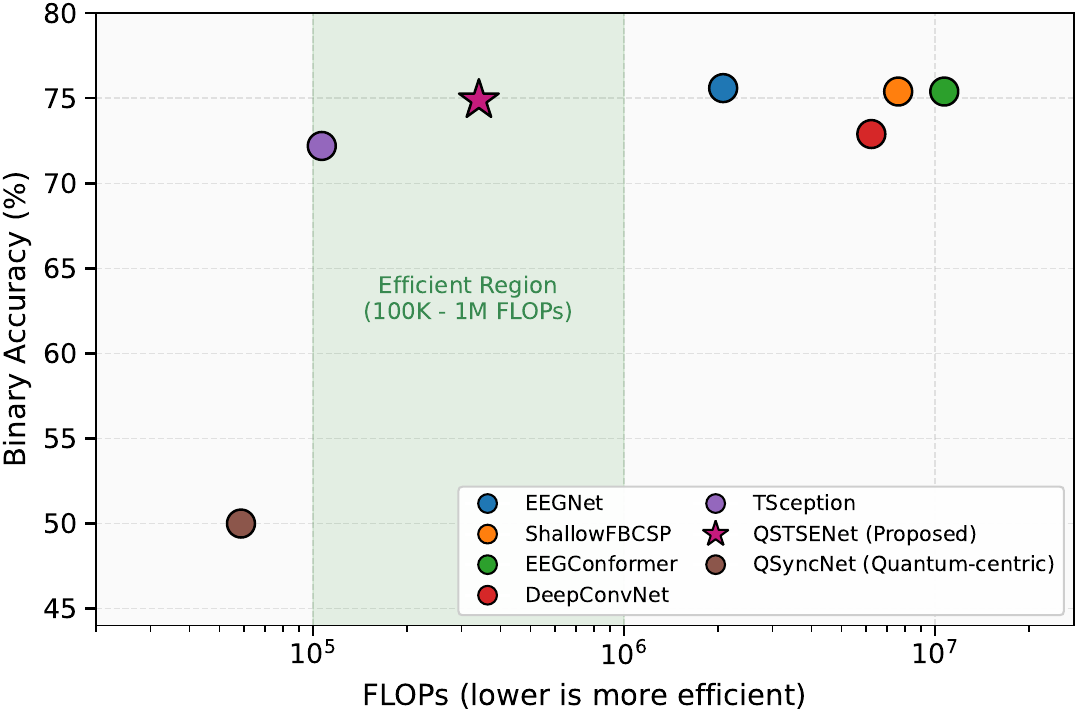}
\caption{Binary accuracy versus FLOPs for all models. QSTSENet lies on the high-accuracy, low-complexity frontier.}
\label{fig:flops}
\end{figure}

Table~\ref{tab:results} reports model size and FLOPs for all models. QSTSENet requires 6.6~KB and 340.88K FLOPs, an over 95\% reduction (96.8\% FLOPs, 97.9\% size) relative to EEGConformer (311.5~KB, 10.69M FLOPs). At 6.6~KB and 340.88K FLOPs, QSTSENet achieved an accuracy within 0.7 percentage points of EEGNet (75.6\%) while requiring approximately six times fewer FLOPs. Among the evaluated models achieving more than 74\% binary accuracy, QSTSENet required the fewest FLOPs. TSception was smaller in model size (4.4 KB) but achieved 2.7 percentage points lower accuracy, whereas QSyncNet remained at chance level. Figure~\ref{fig:flops} illustrates this accuracy–FLOPs trade-off.

\begin{figure*}[!t]
\centering
\begin{subfigure}[b]{0.135\textwidth}
\centering
\includegraphics[width=\textwidth]{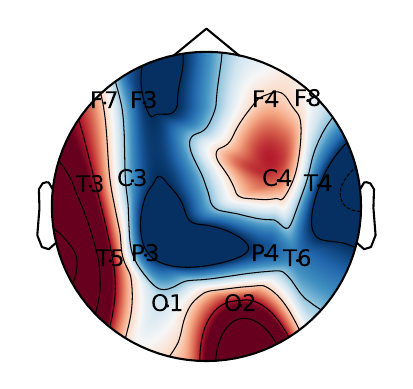}
\caption{EEGNet}
\label{fig:topo_eegnet}
\end{subfigure}
\hfill
\begin{subfigure}[b]{0.135\textwidth}
\centering
\includegraphics[width=\textwidth]{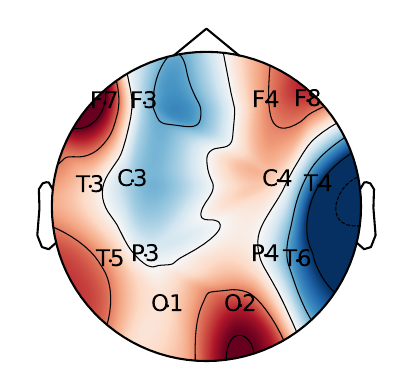}
\caption{ShallowFBCSP}
\label{fig:topo_shallowfbcsp}
\end{subfigure}
\hfill
\begin{subfigure}[b]{0.135\textwidth}
\centering
\includegraphics[width=\textwidth]{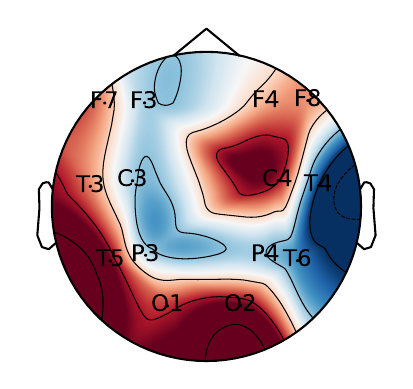}
\caption{EEGConformer}
\label{fig:topo_conformer}
\end{subfigure}
\hfill
\begin{subfigure}[b]{0.135\textwidth}
\centering
\includegraphics[width=\textwidth]{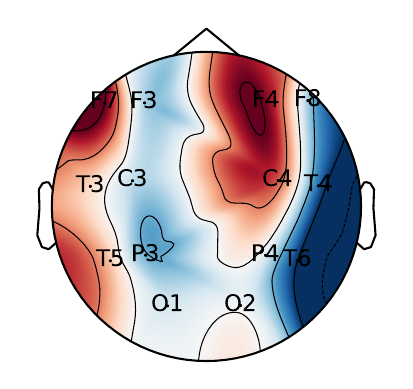}
\caption{DeepConvNet}
\label{fig:topo_deepconvnet}
\end{subfigure}
\hfill
\begin{subfigure}[b]{0.135\textwidth}
\centering
\includegraphics[width=\textwidth]{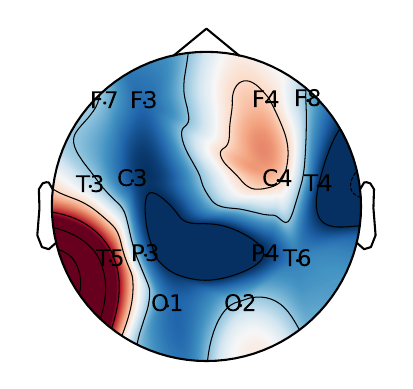}
\caption{TSception}
\label{fig:topo_tsception}
\end{subfigure}
\hfill
\begin{subfigure}[b]{0.135\textwidth}
\centering
\includegraphics[width=\textwidth]{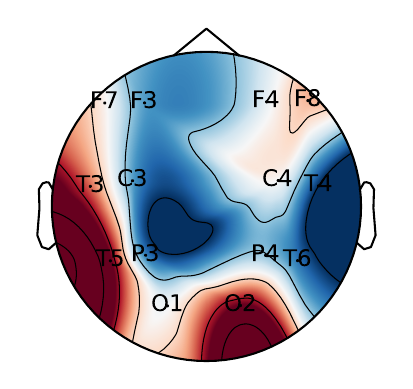}
\caption{QSTSENet}
\label{fig:topo_opt}
\end{subfigure}
\hfill
\begin{subfigure}[b]{0.135\textwidth}
\centering
\includegraphics[width=\textwidth]{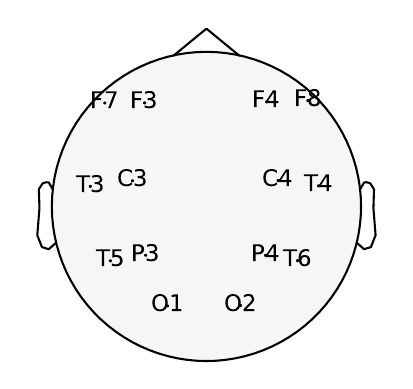}
\caption{QSyncNet}
\label{fig:topo_qsync}
\end{subfigure}
\\[2pt]
\includegraphics[width=0.3\textwidth]{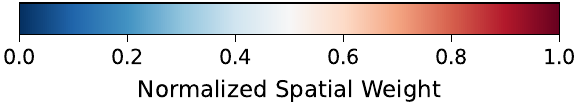}
\caption{Average spatial-filter activation across 5-fold cross-validation projected onto the standard 10-20 montage with electrode positions marked: (a) EEGNet, (b) ShallowFBCSP, (c) EEGConformer, (d) DeepConvNet, (e) TSception, (f) QSTSENet (Proposed), and (g) QSyncNet. Classical models and the proposed QSTSENet consistently emphasize fronto-temporal and temporo-parietal/occipital regions, whereas QSyncNet exhibits nearly uniform spatial weights together with chance-level decoding performance.}
\label{fig:topo_combo}
\end{figure*}

\begin{figure}[!t]
\centering
\begin{subfigure}[b]{0.48\linewidth}
\centering
\includegraphics[width=\textwidth]{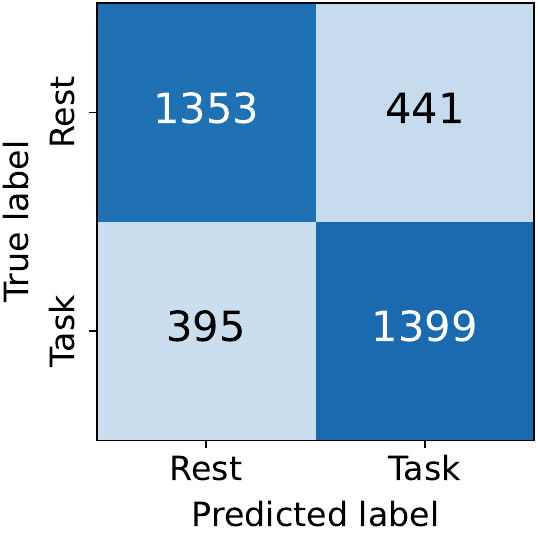}
\caption{}
\label{fig:cm_opt}
\end{subfigure}
\hfill
\begin{subfigure}[b]{0.48\linewidth}
\centering
\includegraphics[width=\textwidth]{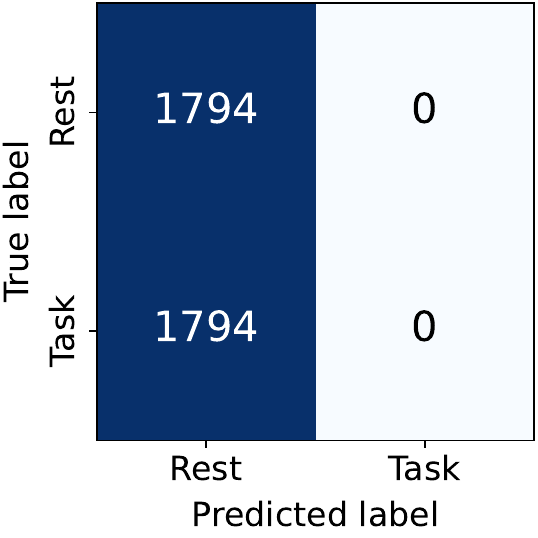}
\caption{}
\label{fig:cm_qsync}
\end{subfigure}
\caption{5-fold aggregate binary confusion matrix of (a) QSTSENet showing balanced recall across rest and task conditions; (b) QSyncNet showing uniform misclassification at chance level.}
\label{fig:cm_combo}
\end{figure}

\subsection{Spatial Filters and Confusion Matrices}
Figure~\ref{fig:topo_combo} shows the average spatial-filter activation across 5-fold cross-validation for all seven benchmarked models projected onto the standard 10-20 montage with electrode locations marked. Across the classical baselines and the proposed QSTSENet, learned spatial weights consistently concentrate in fronto-temporal (F4, F7, F8, T3) and temporo-parietal/occipital (T5, O2) channels. In particular, the spatial filter profile of QSTSENet strongly correlates with those of EEGNet (Pearson $r = 0.918$, $p < 10^{-5}$; Spearman $\rho = 0.868$, $p < 10^{-4}$) and ShallowFBCSP ($r = 0.760$, $p = 0.0016$; $\rho = 0.820$, $p < 10^{-3}$), suggesting that its compact spatial squeeze-and-excitation block captured spatial patterns similar to those learned by established classical architectures. In contrast, QSyncNet’s spatial weights remained nearly uniform, consistent with its chance-level decoding performance.

Figure~\ref{fig:cm_combo} shows the binary confusion matrices for QSTSENet (Fig.~\ref{fig:cm_opt}) and QSyncNet (Fig.~\ref{fig:cm_qsync}). QSTSENet showed balanced recall across the rest and task conditions; QSyncNet showed uniform misclassification at chance level.


\section{Discussion}
\label{sec:discussion}

\subsection{QSyncNet and Quantum-Circuit Trainability}
QSyncNet, which minimized classical spatial-temporal feature extraction and encoded EEG projections directly into qubit phases with Ising ZZ-couplings, remained at chance-level accuracy for both the binary and three-class tasks. Its spatial-coupling map also showed little discriminative structure (Fig.~\ref{fig:topo_qsync}). Subject-level comparisons confirmed that QSyncNet performed significantly worse than the other evaluated architectures.

These findings indicate that the present quantum-centric configuration was difficult to train effectively on this EEG workload-decoding task. Although this behavior is consistent with training difficulties associated with barren plateaus in parameterized quantum circuits~\cite{mcclean2018barren, cerezo2021cost, wang2021noise}, gradient norms or gradient variances were not recorded during training; therefore, the present results do not directly demonstrate the occurrence of a barren plateau. Future studies should explicitly monitor gradient statistics across training and circuit configurations to test this mechanism.

The negative result nevertheless supports the practical motivation for the hybrid QSTSENet design, in which classical spatial-temporal compression reduces the dimensionality of the representation before quantum processing.

\subsection{Performance–Efficiency Trade-off}
QSTSENet achieved 74.9\% binary accuracy with a model size of 6.6 KB and 340.88K FLOPs. Its accuracy was within 0.7 percentage points of EEGNet and 0.5 percentage points of EEGConformer, while requiring approximately six times fewer FLOPs than EEGNet and 96.8\% fewer FLOPs than EEGConformer. Subject-level post-hoc analyses detected no significant differences in accuracy between QSTSENet and the classical baselines after Holm correction. QSTSENet therefore occupies a favorable region of the accuracy–FLOPs trade-off among the evaluated models, combining competitive decoding performance with substantially reduced computational cost.

\subsection{Limitations}
This study is subject to several limitations. First, all quantum circuits were executed on the PennyLane \texttt{default.qubit} state-vector simulator; the effects of gate errors, decoherence, and readout noise on physical devices were not modeled~\cite{wang2021noise}, and no claim is made about performance on quantum hardware, against which error mitigation would additionally be required~\cite{temme2017error}. Second, three-class performance was between 44.7\% and 47.0\% for every model, indicating that the current feature representation does not separate fine-grained workload levels, and cross-task generalization remains an open issue in the workload literature~\cite{abinaya2025acxnet}. Third, the dataset is small (48 participants, single recording site), and no cross-dataset validation was performed, so generalization to other populations and broader BCI benchmarks~\cite{jayaram2018moabb} is untested, an omission that the cross-dataset quantum-EEG line of work~\cite{chen2026exploring,gupta2021subject} highlights as important. Fourth, each model was trained with a single hyperparameter configuration, and the reported margins may shift under tuning. Fifth, the QSyncNet negative result limits the viability of quantum-centric architectures for EEG classification in the NISQ era, at least with the circuit structure evaluated here. 

Finally, although subject-level out-of-fold analyses did not detect significant pairwise differences in accuracy between QSTSENet and the classical baselines after multiple-comparison correction, these results should not be interpreted as formal evidence of statistical equivalence or non-inferiority. Larger datasets and independent multi-site evaluations will be required to more precisely characterize the magnitude of performance differences and assess generalizability.


\section{Conclusion}
\label{sec:conclusion}

This paper presented QSTSENet, a lightweight hybrid quantum–classical architecture for EEG-based cognitive workload classification. On the IEEE STEW dataset, QSTSENet achieved 74.9\% binary accuracy with only 1,687 parameters (6.6 KB) and 340.88K FLOPs. Subject-level out-of-fold analyses detected no significant differences in accuracy between QSTSENet and the classical baselines after multiple-comparison correction, while QSTSENet reduced FLOPs by 96.8\% and model size by 97.9\% relative to EEGConformer. These results indicate that QSTSENet offers competitive decoding performance with substantially reduced computational cost. In contrast, QSyncNet remained at chance-level performance and performed significantly worse than the other architectures, highlighting the importance of the hybrid feature-compression strategy in the present setting. Future work will evaluate QSTSENet on additional datasets, investigate more challenging workload classification settings, and assess its behavior under simulated and physical quantum-hardware constraints.


\section*{Bibliography}
\bibliography{references}


\end{document}